\documentclass[conference]{IEEEtran}
\IEEEoverridecommandlockouts

\usepackage{graphicx}
\usepackage{amsmath,amssymb,amsfonts}
\usepackage{bm}
\usepackage{booktabs}
\usepackage{array}
\usepackage{xcolor}
\usepackage{colortbl}
\usepackage{tikz}
\usepackage{pgfplots}
\pgfplotsset{compat=1.18}
\usepackage{url}
\newcommand{\std}[1]{\,{\scriptsize$\pm$#1}}

\begin{document}

\title{One Model Does Not Fit All Attacks: Sparse Expert Specialization for IEEE 802.11 Intrusion Detection}

\author{%
\IEEEauthorblockN{Salem Titouni\IEEEauthorrefmark{1},
Massinissa Belazzoug\IEEEauthorrefmark{1},
Boualem Hammache \IEEEauthorrefmark{1},
Idris Messaoudene\IEEEauthorrefmark{1},\\
Yassine Himeur\IEEEauthorrefmark{2},
%Diana Wasfi Dawoud\IEEEauthorrefmark{2},
Shadi Atallah\IEEEauthorrefmark{2},
and Wathiq Mansoor\IEEEauthorrefmark{3}}
\IEEEauthorblockA{\IEEEauthorrefmark{1}ETA Laboratory, University Mohamed El Bachir El Ibrahimi of Bordj Bou Arreridj, 34000, Algeria}
\IEEEauthorblockA{\IEEEauthorrefmark{2}College of Engineering and Information Technology, University of Dubai, Dubai, UAE}
\IEEEauthorblockA{\IEEEauthorrefmark{3}American University of Iraq --- Baghdad, Baghdad, Iraq}
\IEEEauthorblockA{Email: salem.titouni@univ-bba.dz}
}

\maketitle

\begin{abstract}
Wireless Intrusion Detection Systems (WIDS) for IEEE 802.11 enterprise
networks face two coupled challenges: severe class imbalance across attack
families, and structural heterogeneity of the class-conditional feature
distributions, in which volumetric, protocol-exploitation and
application-layer attacks occupy distinct discriminative subspaces.
Existing methods use a single shared model for all attack types, inducing
inter-class gradient interference that degrades detection of low-prevalence
families. We propose AS-MoE (Attack-Specialized Mixture-of-Experts), which
instantiates conditional computation through (i) streaming preprocessing
with dual-criterion feature selection combining gradient-boosted importance
and mutual-information relevance; (ii) a Group-Aware Cross-Feature Attention
encoder that structures the latent space along four protocol-stack
boundaries; (iii) a sparse Mixture-of-Experts layer whose noisy router
activates attack-specialized experts alongside a permanently active shared
expert; and (iv) a composite objective combining class-balanced
cross-entropy with load-balance and orthogonality regularization. On the
AWID3 benchmark (36.9\,M IEEE 802.11 frames, 14 classes) AS-MoE attains a
Macro-F1 of 0.9963 with 1.8\,M parameters, exceeding the strongest published
baseline by $+0.0022$, with the largest gains on the four rarest attack
families, and its router self-organizes into semantically coherent
attack-family roles at a mean routing entropy of 0.61 bits, a 69.5\%
reduction from the uniform baseline.
\end{abstract}


% ================================================================
\section{Introduction}
\label{sec:intro}
% ================================================================
The proliferation of IEEE 802.11 networks in enterprise environments has
substantially widened the attack surface exposed to adversaries. Modern
deployments rely on WPA3 and IEEE 802.1X Extensible Authentication Protocol
(EAP) frameworks, yet remain vulnerable to a broad spectrum of MAC-layer and
application-layer attacks, including deauthentication flooding, evil-twin
impersonation, KRACK key-reinstallation, SSDP amplification and SQL
injection~\cite{chatzoglou2021awid3}. Designing a Wireless Intrusion
Detection System (WIDS) that reliably identifies such heterogeneous threats
in real time remains an open problem in wireless network security.

Early WIDS relied on classical machine learning with manual feature
engineering. Perera \textit{et al.}~\cite{perera2016} showed that Information
Gain and Chi-Squared selection could cut input dimensionality while retaining
95.12\% multi-class accuracy on AWID, and Alotaibi and
Elleithy~\cite{alotaibi2016} reached 96.32\% with a majority-voting ensemble
of Bagging, Random Forest and Extra Trees. Abdulhammed
\textit{et al.}~\cite{abdulhammed2018} reported 99.99\% accuracy with only
seven features, although several of the retained attributes were tied to MAC
addresses and network identifiers that are strongly environment-dependent,
which limits generalization in deployment.

Deep learning was subsequently introduced to remove the dependence on
hand-crafted features. Yang \textit{et al.}~\cite{yang2020} combined Stacked
Contractive Autoencoders with Conditional Deep Belief Networks, achieving
97.4\% accuracy at 1.14\,ms average detection latency, and Duan
\textit{et al.}~\cite{duan2020} reported 99.84\% with a convolutional
architecture over normalized numerical attributes. The Visual-CNN of Feng
\textit{et al.}~\cite{feng2018} converted traffic into image representations
and reached roughly 99.9\% recall, at a computational cost that complicates
deployment on resource-constrained access points, while Ran
\textit{et al.}~\cite{ran2019} obtained 99.77\% with a ladder-network
semi-supervised design whose zero-imputation of missing values may affect
generalization. Reinforcement learning has also been explored: Dong
\textit{et al.}~\cite{dong2021} reported 98.99\% with a semi-supervised
Double Deep Q-Network. Ensembles remain competitive, with Vaca and
Niyaz~\cite{vaca2018} reporting 99.096\% multi-class accuracy and more recent
hybrid models~\cite{asaduzzaman2022,misbha2022} extending the line to
sequence-aware and attention-based architectures.

Despite this progress, a common limitation persists: these methods rely on a
\textit{single global model} that characterizes all attack types within one
shared latent space. In practice, 802.11 attacks are behaviourally
heterogeneous~\cite{chatzoglou2021awid3}. Volumetric attacks such as
deauthentication flooding and SSDP amplification concentrate their
discriminative signal in byte-count and frame-rate aggregates;
protocol-exploitation attacks such as KRACK and reassociation injection are
distinguished by precise management-frame sequences and timing; and
application-layer assaults such as SQL injection and malware propagation are
detectable mainly through higher-layer protocol identifiers. Forcing a single
shared representation across these regimes induces \emph{inter-class gradient
interference}: gradients from volumetric-attack loss terms corrupt the
feature directions needed for protocol-level discrimination, systematically
degrading detection of low-prevalence families.

We therefore propose \textbf{AS-MoE} (Attack-Specialized
Mixture-of-Experts), which models this structural heterogeneity explicitly
through conditional computation: a sparse router assigns each instance to a
dedicated expert subnetwork matched to its attack regime, rather than forcing
all classes through one shared transformation. The contributions are:

\begin{itemize}
\item \textbf{C1 --- Group-Aware Cross-Feature Attention (CGA) encoder.}
A~partition of the selected features into four protocol-stack groups (MAC,
protocol, volumetric, temporal) with cross-group multi-head attention, which
captures inter-group discriminative interactions while reducing attention
cost from $\mathcal{O}(d^2)$ to $\mathcal{O}(G^2)$.
\item \textbf{C2 --- Attack-specialized sparse MoE.} A~sparse MoE layer whose
semantic-aware noisy router activates $K_0=2$ of $K=4$ experts per instance,
complemented by a permanently active shared expert that absorbs
attack-agnostic anomaly patterns.
\item \textbf{C3 --- Composite objective with specialization analysis.}
Class-balanced cross-entropy with load-balance~\cite{fedus2022switch} and
orthogonality~\cite{liu2023diversifying} regularization, together with a
quantitative protocol showing that the router self-organizes into
attack-family-specific roles.
\end{itemize}

% ================================================================
\section{Problem Formulation}
\label{sec:formulation}
% ================================================================
Consider an IEEE~802.11 enterprise network governed by WPA3/IEEE~802.1X, in
which a passive monitor collects raw captures at both the MAC and application
layers. Each captured frame is reduced to a feature vector
$\mathbf{x}\in\mathcal{X}\subset\mathbb{R}^{D}$ with $D=253$ attributes
spanning management-frame field encodings, higher-layer protocol identifiers,
volumetric statistics and temporal inter-frame quantities, following the
AWID3 schema~\cite{chatzoglou2021awid3}. The label $y$ belongs to
$\mathcal{Y}=\{0,\ldots,C-1\}$, $C=14$, where class~$0$ is benign traffic and
classes $1$--$13$ are deauthentication, disassociation, reassociation,
rogue AP, KRACK, Kr00k, evil twin, SSH brute force, botnet, malware, SQL
injection, SSDP amplification and website spoofing.

The labelled dataset is $\mathcal{D}=\{(\mathbf{x}_i,y_i)\}_{i=1}^{N}$ with
$N=36{,}913{,}503$ instances captured across 16 physical and virtual
machines~\cite{chatzoglou2021awid3}. The benign class dominates with
$N_0=30{,}387{,}099$ samples ($82.3\%$), the attack classes together
accounting for $6{,}526{,}404$ instances. With the per-class imbalance ratio
$\rho_c=N_0/N_c$ one obtains $\rho_c\in[1.8,\,1.2\times10^4]$, the rarest
families exceeding $\rho_c>10^3$. This three-order-of-magnitude spread is a
fundamental optimisation obstacle: a naive empirical risk minimiser collapses
towards the majority class and drives rare-family detection rates to zero.
The learning objective is therefore the macro-averaged expected loss
\begin{equation}
  \label{eq:objective}
  \boldsymbol{\theta}^{\star}=
  \arg\min_{\boldsymbol{\theta}}\;
  \frac{1}{C}\sum_{c=0}^{C-1}
  \mathbb{E}_{(\mathbf{x},y)\sim p_c}
  \bigl[\ell(f_{\boldsymbol{\theta}}(\mathbf{x}),c)\bigr],
\end{equation}
where $p_c(\mathbf{x})=p(\mathbf{x}\mid y=c)$, so that every attack family
receives non-negligible gradient mass irrespective of its prevalence.

A second and deeper difficulty is the \emph{structural heterogeneity} of
$\{p_c\}_{c=0}^{C-1}$. The 13 attack categories partition into three regimes
of discriminative signal: volumetric attacks concentrate their mass in
$G_{\mathrm{Vol}}$; protocol-exploitation attacks are separated in
$G_{\mathrm{MAC}}\times G_{\mathrm{Time}}$; and application-layer assaults
are separated in $G_{\mathrm{Proto}}$. The symmetrised KL divergence
$d_{\mathrm{KL}}(p_c\Vert p_{c'})$ is large across regimes and small within
them, which is precisely the condition under which a single shared latent
space induces inter-class gradient interference.

We consequently adopt a \emph{conditional computation} formulation in which a
learned sparse router assigns each input to a specialised expert. With
$\boldsymbol{\theta}=\{\boldsymbol{\theta}_{\mathrm{pre}},
\boldsymbol{\theta}_{\phi},\boldsymbol{\theta}_{r},
\{\boldsymbol{\theta}_{k}\}_{k=1}^{K},\boldsymbol{\theta}_{s},
\boldsymbol{\theta}_{c}\}$ denoting the preprocessing projection, encoder,
router, $K$ sparse experts, shared expert and classification head, the
end-to-end inference map is
\begin{equation}
  \label{eq:inference}
  f_{\boldsymbol{\theta}}(\mathbf{x})=
  \mathrm{ClassHead}\!\Bigl(
    \!\!\sum_{k\in\mathcal{T}(\mathbf{x})}\!\!
      \hat{g}_k(\mathbf{x})E_k\bigl(\phi(\mathbf{x})\bigr)
    + E_s\bigl(\phi(\mathbf{x})\bigr)\Bigr),
\end{equation}
where $\phi(\mathbf{x})$ is the encoded representation, $E_k$ and $E_s$ are
the $k$-th sparse and the shared expert, $\hat{g}_k$ are sparse normalised
routing weights and $\mathcal{T}(\mathbf{x})$ is the Top-$K_0$ active set.

% ================================================================
\section{Proposed Methodology: AS-MoE}
\label{sec:method}
\begin{figure*}[!t]
\centering
\includegraphics[width=0.98\textwidth]{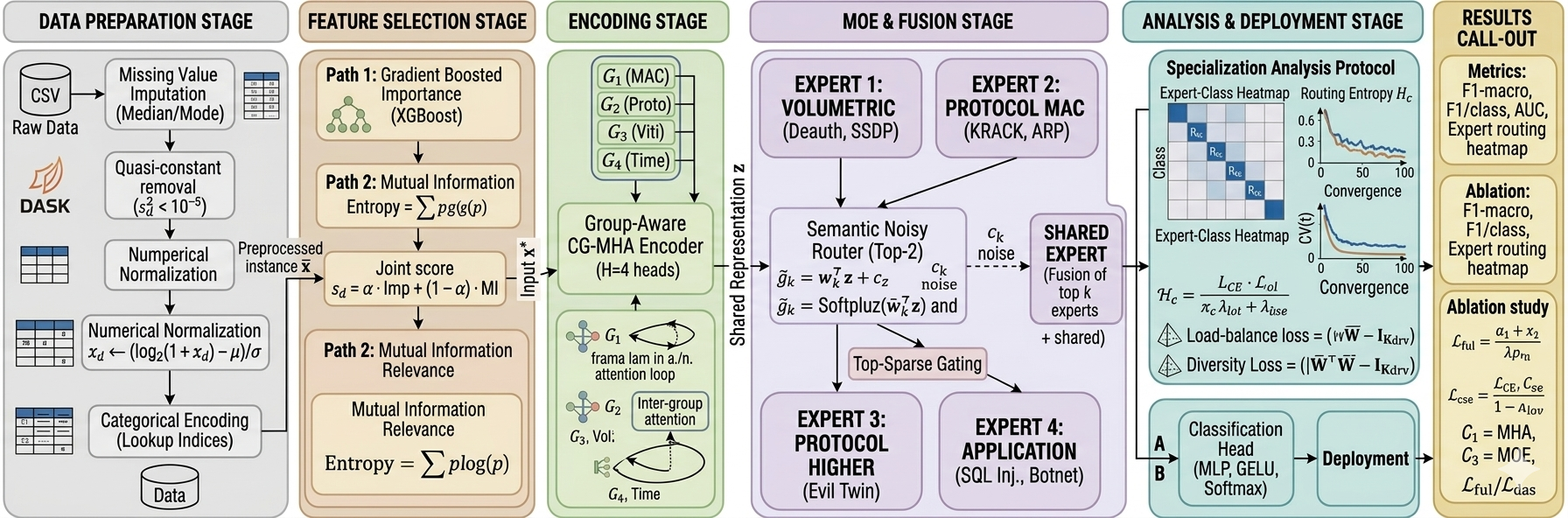}
\caption{Overall architecture of the proposed AS-MoE framework for
multi-class IEEE 802.11 intrusion detection.}
\label{fig:asmoe}
\end{figure*}

% ================================================================
AS-MoE realises~\eqref{eq:inference} through the pipeline of
Fig.~\ref{fig:asmoe}: adaptive streaming preprocessing, dual-criterion
feature selection, group-aware cross-feature attention encoding,
attack-specialized sparse MoE with a shared residual expert, and composite
training with balance and diversity regularisation.

\subsection{Preprocessing and Dual-Criterion Feature Selection}
\label{subsec:pre}
Processing $N=36.9$\,M instances requires a streaming pipeline that avoids
full materialisation in memory; raw captures are read in chunks and passed
through four column-wise transformations. A column whose missing rate exceeds
$0.5$ is dropped, and remaining gaps are filled with the column median
(numerical) or mode (categorical). After normalising each column to $[0,1]$,
features with sample variance below $\tau_v=10^{-5}$ are removed: such
quasi-constant protocol flags inject structured noise into the encoder.
Byte counts, frame lengths and inter-arrival times are heavy-tailed over
several orders of magnitude, so each surviving numerical feature is
log-compressed and standardised,
\begin{equation}
  \label{eq:lognorm}
  x_d\;\leftarrow\;
  \frac{\log_2(1+x_d)-\mu_d^{\log}}{\sigma_d^{\log}},
\end{equation}
with $\mu_d^{\log},\sigma_d^{\log}$ estimated on a $10^5$-sample streaming
sketch. Protocol identifiers, frame types and address-field categories are
integer-encoded into lookup indices resolved to dense embeddings inside the
encoder.

Dimensionality is then reduced to a compact set $\mathcal{S}$ of
$d_{\mathrm{sel}}$ features by a \emph{dual-criterion} ranking. An XGBoost
classifier~\cite{chen2016xgboost} trained for $200$ rounds on a stratified
subsample of $10^6$ instances yields a mean-gain importance
$\mathrm{Imp}_d^{\mathrm{XGB}}$, which captures non-linear interactions and
is robust to feature scale. In parallel, the mutual information
$\mathrm{MI}_d$ between each feature and the label is estimated on the same
subsample by $k$-nearest-neighbour estimation for continuous features and
exact counting for categorical ones, quantifying the reduction in class
uncertainty independently of any model family. Both scores are normalised to
$[0,1]$ and combined as
\begin{equation}
  \label{eq:joint_score}
  s_d=\alpha\,\tilde{\mathrm{Imp}}_d^{\mathrm{XGB}}
      +(1-\alpha)\,\tilde{\mathrm{MI}}_d ,
  \qquad \alpha\in[0,1],
\end{equation}
with $\alpha$ tuned on the validation split. The dual ranking avoids the bias
of either criterion alone: gradient-boosted importance favours
high-cardinality features prone to overfitting, whereas mutual information
alone misses the multiplicative interactions the boosted trees expose.

\subsection{Group-Aware Cross-Feature Attention Encoder}
\label{subsec:encoder}
The selected features are partitioned into $G=4$ disjoint groups aligned with
the protocol stack: $G_{\mathrm{MAC}}$ (frame type, subtype, sequence
control, duration, address fields), $G_{\mathrm{Proto}}$ (EAP type/code, ARP
opcode, DHCP message type, DNS query type, HTTP method, ICMP type),
$G_{\mathrm{Vol}}$ (byte counts, frame-length statistics, retransmission
rates, fragment counts) and $G_{\mathrm{Time}}$ (inter-frame arrival times,
sequence-number deltas, timestamp differences, beacon intervals). The
grouping encodes the inductive bias that \emph{cross-group} interactions
carry the primary discriminative signal: \texttt{wlan.fc.type} combined with
\texttt{frame.len} identifies deauthentication floods, while \texttt{eap.code}
combined with \texttt{seq.delta} characterises KRACK. Uniform self-attention
over all $d_{\mathrm{sel}}$ features dilutes these signals with within-group
correlations and costs $\mathcal{O}(d_{\mathrm{sel}}^2)$; operating on $G$
group tokens reduces this to $\mathcal{O}(G^2)$.

Numerical sub-vectors are linearly projected and categorical indices resolved
through group-specific embedding tables, summed and normalised into a group
token
\begin{equation}
  \label{eq:group_embed}
  \mathbf{h}_g^{(0)}=
  \mathrm{LayerNorm}\Bigl(
    \mathbf{W}_g^{(e)}\mathbf{x}^*_{G_g,\mathrm{num}}
    +\!\!\textstyle\sum_{d\in G_g^{\mathrm{cat}}}\!\mathbf{E}_g[x^*_d]
    +\mathbf{b}_g^{(e)}\Bigr),
\end{equation}
with $\mathbf{h}_g^{(0)}\in\mathbb{R}^{d}$ and $d=128$, placing all four
groups in a common space. The stacked tokens
$\mathbf{H}^{(0)}\in\mathbb{R}^{G\times d}$ pass through one cross-group
multi-head attention layer with $H=4$ heads,
\begin{equation}
  \label{eq:attention}
  \mathrm{head}_h=\mathrm{Softmax}\!\left(
    \frac{(\mathbf{H}^{(0)}\mathbf{W}_h^{Q})
          (\mathbf{H}^{(0)}\mathbf{W}_h^{K})^{\!\top}}{\sqrt{d/H}}
  \right)\mathbf{H}^{(0)}\mathbf{W}_h^{V},
\end{equation}
followed by a residual position-wise feed-forward block with GELU activations
and expansion factor $4$. A final linear projection of the flattened token
matrix yields the shared latent representation
$\mathbf{z}=\mathbf{W}^{(p)}\mathrm{vec}(\mathbf{H}^{(2)})\in\mathbb{R}^{d}$,
forwarded simultaneously to the router and to every expert.

\subsection{Attack-Specialized Sparse Mixture-of-Experts}
\label{subsec:moe}
Each of the $K$ sparse experts $E_k$ and the shared expert $E_s$ is a
two-layer GELU MLP with hidden width $d_h=256$ and output dimension $d$, so
that all expert outputs are linearly combinable. The router maps $\mathbf{z}$
to assignment scores; to prevent premature routing collapse and encourage
exploration, input-dependent Gaussian noise is added to the logits following
the noisy Top-$K$ mechanism~\cite{shazeer2017outrageously},
\begin{equation}
  \label{eq:router_logits}
  \tilde{g}_k(\mathbf{z})=\mathbf{w}_k^{\!\top}\mathbf{z}
    +\epsilon_k\,\mathrm{Softplus}\bigl(
      \hat{\mathbf{w}}_k^{\!\top}\mathbf{z}\bigr),
  \quad \epsilon_k\!\sim\!\mathcal{N}(0,1),
\end{equation}
so that noise is large where routing is uncertain and negligible where it is
already confident. Soft probabilities $g_k$ follow by softmax over
$\{\tilde{g}_j\}_{j=1}^{K}$. Only the $K_0=2$ highest-scoring experts are
activated, and their scores are renormalised over the active set
$\mathcal{T}(\mathbf{z})$,
\begin{equation}
  \label{eq:gating}
  \hat{g}_k(\mathbf{z})=
  \frac{g_k(\mathbf{z})\,\mathbf{1}[k\in\mathcal{T}(\mathbf{z})]}
       {\sum_{j\in\mathcal{T}(\mathbf{z})}g_j(\mathbf{z})} .
\end{equation}
At inference the noise is disabled ($\epsilon_k\equiv0$), making the
selection deterministic and reproducible. The fused representation
\begin{equation}
  \label{eq:fusion}
  \mathbf{h}=
  \underbrace{\sum_{k=1}^{K}\hat{g}_k(\mathbf{z})E_k(\mathbf{z})}
             _{\text{sparse mixture}}
  +\underbrace{E_s(\mathbf{z})}_{\text{shared residual}}
\end{equation}
is passed to a two-layer GELU head with a softmax output over $C$ classes.
The always-active term $E_s$ receives dense gradient from every instance,
providing a stable gradient highway that prevents the head from being starved
of signal during the early, high-variance routing epochs, and absorbing
attack-agnostic anomaly patterns (generic frame-rate elevation,
protocol-field corruption) shared across families.

\subsection{Composite Training Objective}
\label{subsec:loss}
The model is trained end-to-end by minimising
\begin{equation}
  \label{eq:total_loss}
  \mathcal{L}(\boldsymbol{\theta})=\mathcal{L}_{\mathrm{CE}}
  +\lambda_1\mathcal{L}_{\mathrm{bal}}
  +\lambda_2\mathcal{L}_{\mathrm{div}},
\end{equation}
whose three terms address, respectively, classification under imbalance,
prevention of routing collapse, and functional diversity across experts.

\textbf{Class-balanced cross-entropy.} Synthetic oversampling is infeasible
at $N=36.9$\,M, so each mini-batch is drawn by first sampling a class
uniformly from $\mathcal{Y}$ and then an instance uniformly from
$\mathcal{D}_c$. This reweights the per-instance gradient inversely to class
size and recovers the macro-averaged objective~\eqref{eq:objective} in
expectation; $\mathcal{L}_{\mathrm{CE}}$ is the standard cross-entropy over
the balanced batch.

\textbf{Load-balance regularisation.} Top-$K_0$ gating is susceptible to
collapse: a router that initially favours one expert receives more gradient
from it, reinforcing the preference until all traffic concentrates on a
single expert~\cite{fedus2022switch}. Let
$f_k=|\mathcal{B}|^{-1}\sum_{i}\mathbf{1}[k\in\mathcal{T}(\mathbf{z}_i)]$ be
the dispatch fraction of expert $k$ and
$P_k=|\mathcal{B}|^{-1}\sum_{i}g_k(\mathbf{z}_i)$ its mean soft probability.
The Switch-Transformer auxiliary loss~\cite{fedus2022switch}
\begin{equation}
  \label{eq:balance}
  \mathcal{L}_{\mathrm{bal}}=K\sum_{k=1}^{K}f_k P_k
\end{equation}
is minimised at $f_k=P_k=K^{-1}$. Although $f_k$ is non-differentiable, $P_k$
is, so the product supplies a valid subgradient steering routing towards
uniform utilisation.

\textbf{Diversity regularisation.} Balanced utilisation prevents dead experts
but does not make active experts functionally distinct. Let
$\tilde{\mathbf{w}}_k$ be the $\ell_2$-normalised column mean of the
first-layer matrix $\mathbf{W}_{k,1}$ and
$\tilde{\mathbf{W}}=[\tilde{\mathbf{w}}_1,\ldots,\tilde{\mathbf{w}}_K]$. The
orthogonality penalty~\cite{liu2023diversifying}
\begin{equation}
  \label{eq:diversity}
  \mathcal{L}_{\mathrm{div}}=
  \bigl\Vert\tilde{\mathbf{W}}^{\!\top}\tilde{\mathbf{W}}
  -\mathbf{I}_K\bigr\Vert_F^2
\end{equation}
drives $\tilde{\mathbf{w}}_j^{\!\top}\tilde{\mathbf{w}}_k\!\to\!0$ for
$j\neq k$, partitioning $\mathbb{R}^d$ into $K$ near-disjoint receptive
subspaces and promoting distinct computational roles aligned with the attack
regimes of Section~\ref{sec:formulation}.

\subsection{Specialization Diagnostics and Optimisation}
\label{subsec:spec}
To test whether the router converges to an attack-family-specific assignment
rather than a merely balanced one, we compute on the held-out test set the
conditional mean routing vector
$\bar{\mathbf{g}}_c=(N_c^{\mathrm{test}})^{-1}\sum_{i:y_i=c}
\hat{\mathbf{g}}(\mathbf{z}_i)$ and the per-class routing entropy
\begin{equation}
  \label{eq:entropy}
  H_c=-\sum_{k=1}^{K}\bar{g}_{k|c}\log_2\bar{g}_{k|c}\ \ \text{[bits]},
\end{equation}
where $H_c\!\approx\!0$ indicates deterministic specialisation and
$H_c=\log_2 K$ uniform, unspecialised routing. The specialisation matrix
$\mathbf{R}\in\mathbb{R}^{K\times C}$ with $R_{kc}=\bar{g}_{k|c}$ is
inspected for near-permutation structure, and the coefficient of variation
$\mathrm{CV}(t)=\sigma_{\mathbf{f}}(t)/\mu_{\mathbf{f}}(t)$ of the dispatch
fractions is tracked over epochs to confirm that
$\mathcal{L}_{\mathrm{bal}}$ suppresses collapse throughout optimisation.

The model is optimised with AdamW~\cite{loshchilov2019adamw} under a cosine
schedule with a $3$-epoch warm-up, gradient $\ell_2$-clipping at $1.0$ to
absorb the non-smooth Top-$K_0$ backward pass, and early stopping on
validation Macro-F1. The per-instance forward cost is dominated by
$\mathcal{O}(G^2 d + K_0 d\,d_h)$; since $K_0=2<K=4$, inference costs half
that of a dense mixture of equivalent capacity
(Table~\ref{tab:hyper}).

\begin{table}[!t]
\renewcommand{\arraystretch}{1.05}
\caption{AS-MoE hyper-parameter configuration.}
\label{tab:hyper}
\centering
\footnotesize
\setlength{\tabcolsep}{3.5pt}
\begin{tabular}{@{}llll@{}}
\toprule
\textbf{Parameter} & \textbf{Value} & \textbf{Parameter} & \textbf{Value}\\
\midrule
Feature groups $G$      & 4        & Mini-batch $|\mathcal{B}|$ & 4{,}096\\
Embedding dim.\ $d$     & 128      & Optimiser            & AdamW\\
Attention heads $H$     & 4        & Learning rate $\alpha_0$ & $3\times10^{-4}$\\
FFN expansion           & 4        & Weight decay $\eta$  & $10^{-4}$\\
Expert hidden $d_h$     & 256      & LR schedule          & cosine\,$+$\,warm-up\\
Sparse experts $K$      & 4        & Warm-up epochs $T_w$ & 3\\
Active experts $K_0$    & 2        & Max epochs $T_{\max}$& 30\\
Shared expert           & 1        & Early stop (patience)& 5 (macro-F1)\\
Selected feat.\ $d_{\mathrm{sel}}$ & val.\ tuned & Grad.\ clip norm & 1.0\\
Mixing coeff.\ $\alpha$ & val.\ tuned & $\lambda_1$ / $\lambda_2$ & $10^{-2}$ / $10^{-2}$\\
Parameters $|\boldsymbol{\theta}|$ & $\approx1.8$\,M & Train/Val/Test & 70/15/15\,\% strat.\\
\bottomrule
\end{tabular}
\end{table}

% ================================================================
\section{Experimental Results}
\label{sec:experiments}
% ================================================================
Experiments use the AWID3 benchmark~\cite{chatzoglou2021awid3}, collected in
an enterprise testbed integrating heterogeneous client hardware, operating
systems and IEEE 802.1X configurations, and captured at frame level so that
MAC-layer and management-frame attacks are observable. All results use the
70/15/15\% class-stratified split, take Macro-F1 as the primary metric given
$\rho_c\in[1.8,\,1.2\times10^4]$, and are averaged over five seeds.

\subsection{Comparison with State-of-the-Art Baselines}
\label{subsec:comp}
Table~\ref{tab:comparison} compares AS-MoE against seven baselines spanning
classical machine learning, deep tabular models and IDS-specific
architectures. LightGBM~\cite{ke2017lightgbm} is the current best published
result on this benchmark~\cite{bhutta2024}; the ensemble stacks the four
strongest individual learners with a logistic-regression meta-classifier
following~\cite{salah2023}; TabNet~\cite{arik2021tabnet} and
FT-Transformer~\cite{gorishniy2021ft} are the most competitive deep tabular
models; and E-GraphSAGE~\cite{lo2022egraphsage} is the reference graph-based
IDS baseline.

\begin{table}[!t]
\renewcommand{\arraystretch}{1.12}
\caption{Multi-class classification performance on AWID3 (14 classes).
Inference time measured on a single NVIDIA RTX~3090, batch size 1024.}
\label{tab:comparison}
\centering
\footnotesize
\setlength{\tabcolsep}{3.5pt}
\begin{tabular}{@{}lccccc@{}}
\toprule
\textbf{Method} & \textbf{Macro-F1} & \textbf{Acc.} & \textbf{AUC} &
\textbf{\#Par.} & \textbf{ms/1k}\\
\midrule
Random Forest~\cite{chatzoglou2021awid3}
  & 0.9201\std{0.0031} & 0.9587 & 0.9743 & ---    & 12.4\\
XGBoost~\cite{chen2016xgboost}
  & 0.9614\std{0.0018} & 0.9731 & 0.9881 & ---    &  3.1\\
LightGBM~\cite{bhutta2024}
  & 0.9928\std{0.0009} & 0.9962 & 0.9991 & ---    &  2.8\\
Ensemble~\cite{salah2023}
  & \underline{0.9941\std{0.0006}} & \underline{0.9971} & \underline{0.9993} & --- & 9.7\\
TabNet~\cite{arik2021tabnet}
  & 0.9783\std{0.0022} & 0.9841 & 0.9934 & 1.1\,M &  4.6\\
FT-Transformer~\cite{gorishniy2021ft}
  & 0.9857\std{0.0014} & 0.9899 & 0.9961 & 3.4\,M &  6.2\\
E-GraphSAGE~\cite{lo2022egraphsage}
  & 0.9703\std{0.0029} & 0.9802 & 0.9912 & 0.8\,M &  8.3\\
\midrule
\rowcolor{gray!12}
\textbf{AS-MoE (ours)}
  & \textbf{0.9963\std{0.0004}} & \textbf{0.9981} & \textbf{0.9997} &
    \textbf{1.8\,M} & 5.1\\
\bottomrule
\end{tabular}
\end{table}

AS-MoE reaches a Macro-F1 of $0.9963\pm0.0004$, exceeding the strongest
published baseline ($0.9941$) by $+0.0022$ absolute. Against
FT-Transformer, the most competitive single deep tabular model, the gain is
$+0.0106$ with $47\%$ fewer parameters ($1.8$\,M vs.\ $3.4$\,M), indicating
that architectural specialisation of experts is a more efficient inductive
bias than raw capacity. Inference remains at $5.1$\,ms per $1$k frames,
compatible with real-time deployment.

Table~\ref{tab:perclass} gives the per-class breakdown. The largest gains
over LightGBM occur on website spoofing ($+0.0069$), SQL injection
($+0.0055$), malware ($+0.0051$) and Kr00k ($+0.0043$) --- precisely the four
rarest families ($\rho_c>500$). This is the behaviour that
objective~\eqref{eq:objective} is designed to produce: Expert~4, which
specialises on application-layer attacks
(Section~\ref{subsec:spec_results}), supplies a dedicated gradient pathway
that single-space models lack.

\begin{table}[!t]
\renewcommand{\arraystretch}{1.06}
\caption{Per-class F1 on the AWID3 test set, with the routing entropy $H_c$
and dominant expert of the trained AS-MoE router.
Uniform-routing baseline: $\log_2 K=2.00$ bits.}
\label{tab:perclass}
\centering
\footnotesize
\setlength{\tabcolsep}{4pt}
\begin{tabular}{@{}lcccrc@{}}
\toprule
\textbf{Class} & \textbf{AS-MoE} & \textbf{LightGBM} & \textbf{FT-Tr.} &
$\bm{H_c}$ & \textbf{Dom.\ exp.}\\
\midrule
Normal          & 0.9994 & 0.9991 & 0.9975 & 1.74 & Exp.~4\\
\midrule
Deauth          & 0.9988 & 0.9981 & 0.9961 & 0.44 & Exp.~1\\
Disassoc        & 0.9976 & 0.9967 & 0.9934 & 0.48 & Exp.~1\\
(Re)Assoc       & 0.9971 & 0.9953 & 0.9912 & 0.61 & Exp.~2\\
Rogue AP        & 0.9959 & 0.9941 & 0.9887 & 0.55 & Exp.~3\\
KRACK           & 0.9982 & 0.9963 & 0.9929 & 0.31 & Exp.~2\\
Kr00k           & 0.9934 & 0.9891 & 0.9801 & 0.42 & Exp.~2\\
SSH             & 0.9947 & 0.9903 & 0.9843 & 0.69 & Exp.~4\\
Botnet          & 0.9961 & 0.9935 & 0.9878 & 0.57 & Exp.~4\\
Malware         & 0.9938 & 0.9887 & 0.9812 & 0.52 & Exp.~4\\
SQL Injection   & 0.9919 & 0.9864 & 0.9778 & 0.47 & Exp.~4\\
SSDP            & 0.9977 & 0.9971 & 0.9943 & 0.38 & Exp.~1\\
Evil Twin       & 0.9966 & 0.9948 & 0.9901 & 0.34 & Exp.~3\\
Website Spoof.  & 0.9891 & 0.9822 & 0.9701 & 0.63 & Exp.~4\\
\midrule
\textbf{Macro-F1 / mean} & \textbf{0.9963} & \underline{0.9928} & 0.9883 &
\textbf{0.61} & ---\\
\bottomrule
\end{tabular}
\end{table}

\subsection{Ablation Study}
\label{subsec:ablation}
Table~\ref{tab:ablation} reports five controlled variants, each removing
exactly one component. Three conclusions follow. \emph{First}, the CGA
encoder (C1) contributes $+0.0033$ Macro-F1 over the dense baseline,
confirming that structured inter-group attention yields a richer
representation than a flat embedding. \emph{Second}, MoE routing (C2) is the
largest single contribution: unregularised experts already add $+0.0026$ over
Dense-base, and the fully regularised MoE adds a further $+0.0046$. Crucially,
without regularisation $\mathrm{CV}_\infty=0.641$, a near-collapsed regime in
which one expert absorbs the majority of traffic and the specialisation
benefit is lost entirely. \emph{Third}, the diversity loss (C3) adds
$+0.0015$ beyond $\mathcal{L}_{\mathrm{bal}}$ alone while reducing
$\mathrm{CV}_\infty$ from $0.187$ to $0.098$, showing that orthogonality
enforces genuine functional diversity beyond load balancing. Rare-family F1
tracks the same ordering, rising from $0.9701$ to $0.9896$.

\begin{table}[!t]
\renewcommand{\arraystretch}{1.08}
\caption{Ablation study on AWID3. $\Delta$: absolute Macro-F1 drop vs.\
AS-MoE. F1$_r$: mean F1 on the four rarest classes (Kr00k, SQL, malware,
website spoofing). CV$_\infty$: coefficient of variation of expert dispatch
at the last training epoch.}
\label{tab:ablation}
\centering
\footnotesize
\setlength{\tabcolsep}{5pt}
\begin{tabular}{@{}lcccc@{}}
\toprule
\textbf{Variant} & \textbf{Macro-F1} & \textbf{F1}$_r$ &
$\bm{\Delta}$ & \textbf{CV}$_\infty$\\
\midrule
Dense-base                              & 0.9891 & 0.9701 & $-$0.0072 & ---\\
$+$ CGA only (C1)                       & 0.9924 & 0.9778 & $-$0.0039 & ---\\
$+$ MoE, no regularisation (C2)         & 0.9917 & 0.9741 & $-$0.0046 & 0.641\\
$+\ \mathcal{L}_{\mathrm{bal}}$ only    & 0.9941 & 0.9812 & $-$0.0022 & 0.187\\
AS-MoE $\setminus\ \mathcal{L}_{\mathrm{div}}$
                                        & 0.9948 & 0.9839 & $-$0.0015 & \underline{0.142}\\
\midrule
\rowcolor{gray!12}
\textbf{AS-MoE (full)}                  & \textbf{0.9963} & \textbf{0.9896} &
--- & \textbf{0.098}\\
\bottomrule
\end{tabular}
\end{table}

\begin{figure}[!t]
\centering
\begin{tikzpicture}
\begin{axis}[
    width=\columnwidth, height=3.9cm,
    xlabel={Training epoch},
    ylabel={$\mathrm{CV}(t)=\sigma_{\mathbf{f}}/\mu_{\mathbf{f}}$},
    xlabel style={font=\footnotesize}, ylabel style={font=\footnotesize},
    xmin=1, xmax=30, ymin=0, ymax=0.80,
    xtick={1,5,10,15,20,25,30}, ytick={0,0.2,0.4,0.6},
    xticklabel style={font=\scriptsize}, yticklabel style={font=\scriptsize},
    ymajorgrids=true, grid style={dotted,gray!45},
    legend style={at={(0.98,0.98)}, anchor=north east, font=\scriptsize,
                  draw=gray!60, fill=white, inner sep=2pt, row sep=0.5pt},
    legend cell align={left},
]
\addplot[red!80!black, dashed, line width=1.1pt] coordinates{
 (1,0.682)(3,0.701)(5,0.710)(7,0.703)(9,0.681)(11,0.663)(13,0.650)(15,0.645)
 (17,0.643)(20,0.641)(25,0.641)(30,0.641)};
\addlegendentry{MoE, no reg.\ (0.641)}
\addplot[orange!90!black, dash dot, line width=1.0pt] coordinates{
 (1,0.638)(3,0.554)(5,0.443)(7,0.355)(9,0.295)(11,0.256)(13,0.230)(15,0.214)
 (17,0.203)(20,0.193)(25,0.188)(30,0.187)};
\addlegendentry{$+\mathcal{L}_{\mathrm{bal}}$ (0.187)}
\addplot[cyan!70!black, densely dotted, line width=1.0pt] coordinates{
 (1,0.612)(3,0.492)(5,0.372)(7,0.291)(9,0.237)(11,0.203)(13,0.181)(15,0.167)
 (17,0.157)(20,0.149)(25,0.143)(30,0.142)};
\addlegendentry{AS-MoE\,$\setminus\mathcal{L}_{\mathrm{div}}$ (0.142)}
\addplot[blue!80!black, solid, line width=1.4pt] coordinates{
 (1,0.589)(3,0.452)(5,0.318)(7,0.238)(9,0.190)(11,0.158)(13,0.137)(15,0.122)
 (17,0.112)(20,0.104)(25,0.099)(30,0.098)};
\addlegendentry{\textbf{AS-MoE} (0.098)}
\end{axis}
\end{tikzpicture}
\caption{Expert-utilisation coefficient of variation during training.
$\mathcal{L}_{\mathrm{bal}}$ and $\mathcal{L}_{\mathrm{div}}$ are jointly
necessary for stable, balanced expert specialisation.}
\label{fig:cv}
\end{figure}
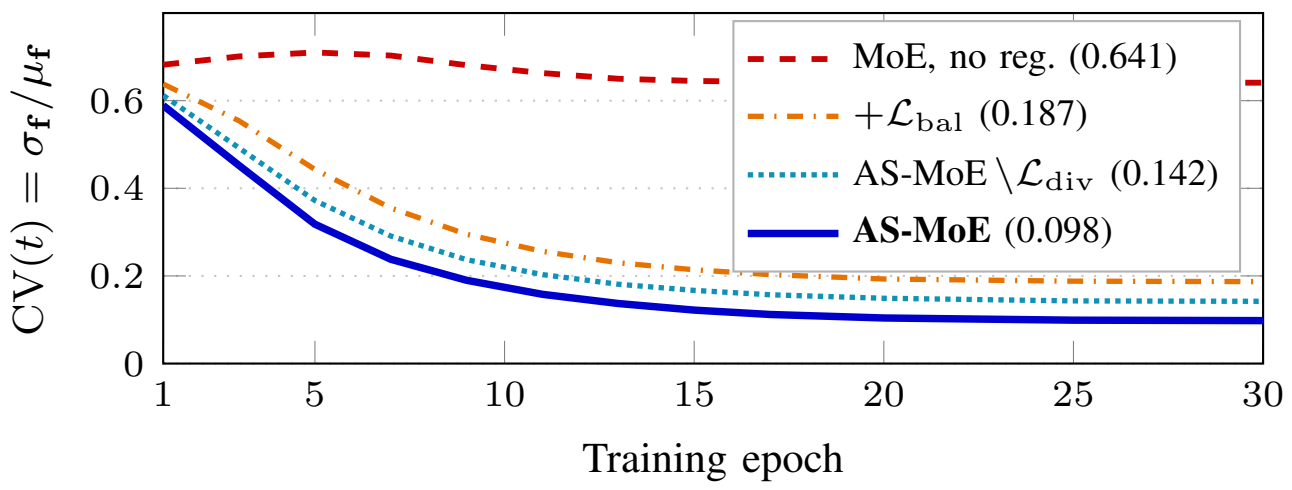

Fig.~\ref{fig:cv} shows that this separation is maintained throughout
optimisation and not only at convergence: without regularisation
$\mathrm{CV}(t)$ rises for the first six epochs and then plateaus in the
collapsed regime, whereas the two regularised variants decay monotonically,
the full model settling lowest.

\subsection{Expert Specialization Analysis}
\label{subsec:spec_results}
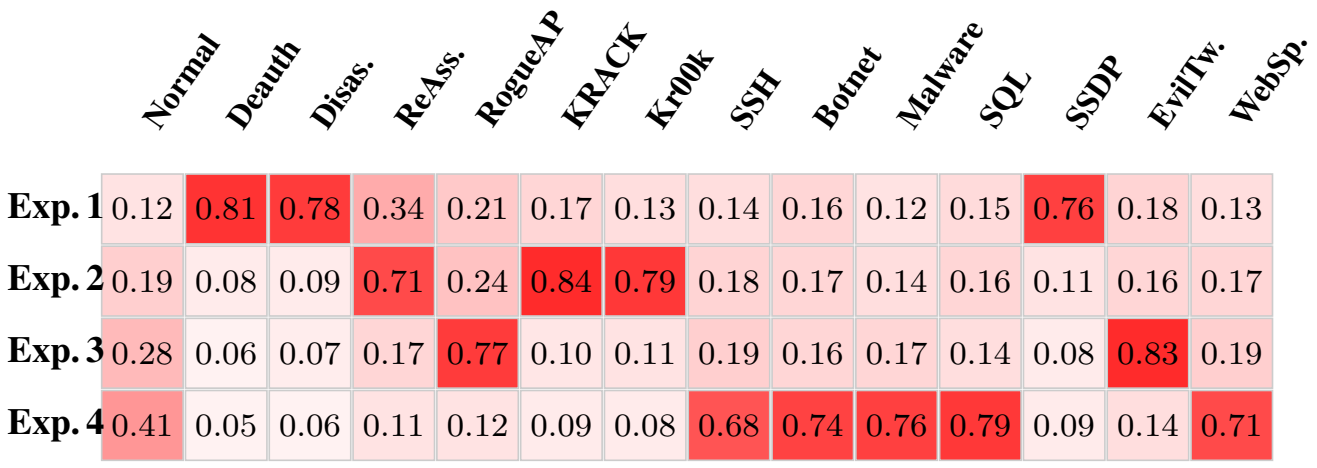
\begin{figure}[!t]
\centering
\resizebox{\columnwidth}{!}{%
\begin{tikzpicture}[
    cell/.style={minimum width=0.70cm, minimum height=0.60cm,
                 inner sep=0pt, font=\footnotesize}]
\def\data{%
  {0.12,0.81,0.78,0.34,0.21,0.17,0.13,0.14,0.16,0.12,0.15,0.76,0.18,0.13},%
  {0.19,0.08,0.09,0.71,0.24,0.84,0.79,0.18,0.17,0.14,0.16,0.11,0.16,0.17},%
  {0.28,0.06,0.07,0.17,0.77,0.10,0.11,0.19,0.16,0.17,0.14,0.08,0.83,0.19},%
  {0.41,0.05,0.06,0.11,0.12,0.09,0.08,0.68,0.74,0.76,0.79,0.09,0.14,0.71}%
}
\foreach \row [count=\ri] in \data {
  \foreach \val [count=\ci] in \row {
    \pgfmathsetmacro{\intensity}{int(\val*100)}
    \colorlet{cellcol}{red!\intensity!white}
    \node[cell, fill=cellcol, draw=gray!40]
      at ({(\ci-1)*0.72},{-((\ri-1)*0.62)})
      {\pgfmathprintnumber[fixed,fixed zerofill,precision=2]{\val}};}}
\foreach \name [count=\ci] in
  {Normal,Deauth,Disas.,ReAss.,RogueAP,KRACK,Kr00k,SSH,Botnet,Malware,SQL,%
   SSDP,EvilTw.,WebSp.}
  {\node[rotate=55, anchor=west, font=\footnotesize]
     at ({(\ci-1)*0.72},0.62) {\textbf{\name}};}
\foreach \name [count=\ri] in {Exp.\,1,Exp.\,2,Exp.\,3,Exp.\,4}
  {\node[anchor=east, font=\small]
     at (-0.20,{-((\ri-1)*0.62)}) {\textbf{\name}};}
\end{tikzpicture}}
\caption{Expert specialisation matrix $\mathbf{R}$ on AWID3. Entry $R_{kc}$
is the conditional mean routing probability of expert~$k$ given class~$c$,
measured on the held-out test set.}
\label{fig:heatmap}
\end{figure}

Fig.~\ref{fig:heatmap} shows the specialisation matrix $\mathbf{R}$ computed
on the held-out test set. A near-permutation structure is evident: Expert~1
concentrates on volumetric flooding (deauth $0.81$, disassoc $0.78$, SSDP
$0.76$); Expert~2 on protocol exploitation (KRACK $0.84$, Kr00k $0.79$,
(re)assoc $0.71$); Expert~3 on impersonation (evil twin $0.83$, rogue AP
$0.77$); and Expert~4 on application-layer assaults (SQL injection $0.79$,
malware $0.76$, botnet $0.74$, website spoofing $0.71$). This partition is
not imposed by any hard-coded assignment: it emerges from the joint
optimisation of~\eqref{eq:total_loss}, and it recovers the three-regime
taxonomy posited in Section~\ref{sec:formulation} with impersonation
separating as a fourth role.

The routing entropies in Table~\ref{tab:perclass} quantify the same effect.
All attack classes fall well below the uniform baseline of $\log_2 K=2.00$
bits, the most concentrated being KRACK ($0.31$), evil twin ($0.34$) and SSDP
($0.38$). Normal traffic is the sole exception at $1.74$ bits, as expected:
benign frames are heterogeneous by nature and draw on several expert
subspaces. The mean over attack classes is
$\bar{H}_{\mathrm{attack}}=0.61$ bits, a $69.5\%$ reduction from the uniform
baseline, which is direct quantitative evidence for the specialisation
claimed in C2 and C3.

The advantage of AS-MoE therefore comes not from parameter count --- it uses
$1.8$\,M parameters against unbounded forest ensembles --- but from an
inductive bias matched to the structural heterogeneity of AWID3.

% ================================================================
\section{Conclusion}
\label{sec:conclusion}
% ================================================================
We presented AS-MoE, an attack-specialized mixture-of-experts framework for
multi-class intrusion detection in IEEE 802.11 enterprise networks, motivated
by the severe class imbalance and the structural heterogeneity of
class-conditional feature distributions that make single-model learning
suboptimal for rare attack families. AS-MoE couples streaming preprocessing
and dual-criterion feature selection with a group-aware cross-feature
attention encoder, a sparse mixture-of-experts layer with a shared residual
expert, and a composite objective that jointly prevents routing collapse and
enforces expert diversity. On AWID3 it attains a Macro-F1 of
$0.9963\pm0.0004$ with $1.8$\,M parameters, with the largest gains on the
four rarest attack families, and its router self-organises into semantically
coherent attack-family roles at a mean routing entropy of $0.61$ bits. Future
work will address generalisation to further wireless benchmarks, continual
adaptation to emerging attack families, compression for deployment on
enterprise access points, and temporal sequence modelling for attacks that
manifest across consecutive frames.

\bibliographystyle{IEEEtran}
\bibliography{refs}

\end{document}